\documentclass[10pt,conference]{IEEEtran}

\usepackage{parcolumns}
\usepackage{booktabs,makecell,tabularx}
\usepackage{algorithmic}
\usepackage{graphicx}
\usepackage{textcomp}
\usepackage{xcolor}
\usepackage{lipsum}
\usepackage{caption}
\usepackage{subcaption}
\usepackage{framed}
\usepackage{color}
\usepackage{soul}
\usepackage[export]{adjustbox}
\usepackage[hidelinks]{hyperref}
\usepackage{algorithm}
\usepackage{subfiles}
\usepackage{verbatim}
\usepackage{listing}
\usepackage{listings}
\usepackage{enumitem}
\definecolor{rqsumgray}{gray}{0.95}
\newenvironment{rqsummary}[1][Summary.]{%
  \MakeFramed{\advance\hsize-\width\FrameRestore}%
  \noindent\textbf{#1}~\ignorespaces}%
 {\endMakeFramed}
\usepackage{tikz}
\usetikzlibrary{arrows.meta,positioning,calc,backgrounds}
\usepackage{multirow}
\usepackage{multicol}
\usepackage{pifont}

\definecolor{codebg}{rgb}{0.965,0.965,0.965}
\definecolor{codeframe}{rgb}{0.75,0.75,0.75}
\definecolor{kwcolor}{rgb}{0.00,0.00,0.62}
\definecolor{cmtcolor}{rgb}{0.42,0.42,0.42}
\definecolor{strcolor}{rgb}{0.55,0.13,0.13}
\definecolor{numcolor}{rgb}{0.55,0.13,0.13}

\lstdefinelanguage{Rust}{
  morekeywords={fn,pub,unsafe,if,else,while,loop,for,in,let,mut,struct,
    impl,match,return,as,use,extern,static,const,true,false,Some,None,
    Box,drop,self,Self,type,enum,trait,where,move,ref,dyn,crate,super},
  sensitive=true,
  morecomment=[l]{//},
  morestring=[b]"
}

\lstdefinestyle{codebase}{
  backgroundcolor=\color{codebg},
  rulecolor=\color{codeframe},
  basicstyle=\ttfamily\scriptsize,
  keywordstyle=\color{kwcolor}\bfseries,
  commentstyle=\color{cmtcolor}\itshape,
  stringstyle=\color{strcolor},
  numberstyle=\tiny\color{numcolor},
  breaklines=true,
  columns=fullflexible,
  keepspaces=true,
  showstringspaces=false,
  frame=single,
  framesep=3pt,
  xleftmargin=2pt,
  xrightmargin=2pt,
  aboveskip=4pt,
  belowskip=2pt,
  escapeinside={(@}{@)}
}
\lstdefinestyle{cstyle}{style=codebase,language=C}
\lstdefinestyle{ruststyle}{style=codebase,language=Rust}
\definecolor{hlop}{rgb}{1.0,0.86,0.42}
\newcommand{\hlc}[1]{{\setlength{\fboxsep}{0.6pt}\colorbox{hlop}{#1}}}

\renewcommand{\hl}[1]{#1}
\newcommand{\prog}[1]{\texttt{#1}}

\newcommand{\para}[1]{\textbf{#1.}\ }

\newcommand{\citeme}[1]{%
  \begingroup
  \definecolor{hlcolor}{RGB}{255, 226, 176}\sethlcolor{hlcolor}%
  \textcolor{orange}{\hl{\textbf{CITE}}}%
  \endgroup
}

\def\BibTeX{{\rm B\kern-.05em{\sc i\kern-.025em b}\kern-.08em
    T\kern-.1667em\lower.7ex\hbox{E}\kern-.125emX}}

\begin{document}
\bstctlcite{BSTcontrol}

\title{What Passing Tests Fail to Reveal About Automated C-to-Rust Translation}

\author{
\IEEEauthorblockN{Sadegh AlMahdi Kazemi Zarkouei}
\IEEEauthorblockA{Department of Computer Science\\
University of Houston\\
Houston, TX, USA\\
skazemiz@cougarnet.uh.edu}
\and
\IEEEauthorblockN{Ali Shokri}
\IEEEauthorblockA{Department of Computer Science\\
University of Houston\\
Houston, TX, USA\\
ashokri@uh.edu}
}

\maketitle

\begingroup
\renewcommand{\thefootnote}{}
\footnotetext{This work has been submitted to the IEEE for possible publication. Copyright may be transferred without notice, after which this version may no longer be accessible.}
\endgroup

\begin{abstract}
Migrating legacy C code to Rust aims to improve software safety while preserving program behavior. This poses challenges for program comprehension, as transpilers need to correctly interpret source-program semantics and account for differences in memory management, pointer semantics, and error handling. However, it remains unclear whether the safety-oriented transformations of existing transpilers achieve their intended safety improvements without introducing new defects. In this paper, we study 261 automated translations from eight transpilers and seven human-written implementations of 64 C programs across five benchmarks. Our evaluation combines coverage-guided fuzzing, runtime defect detection, differential execution, and root cause analysis.  Despite passing existing tests, automated translations retain existing defects and introduce 56 defect causes with runtime reports, including 16 memory safety violations. C2SaferRust and PR2, despite their safety objectives, account for 19 of the 20 introduced memory safety and memory management defect causes. We further find that runtime defects can remain undetected by behavioral comparison, while behavioral deviations can occur without runtime reports. Our root cause analysis explains why these safety-oriented transformations can introduce defects, through recurring translation decisions involving pointer handling, ownership conversions, interface mismatches, input interpretation, and error handling. These findings highlight the need for both behavioral comparison and runtime defect detection when validating C-to-Rust translations.
\end{abstract}


\section{Introduction}
\begin{figure*}[t]
\centering
\includegraphics[width=0.66\textwidth]{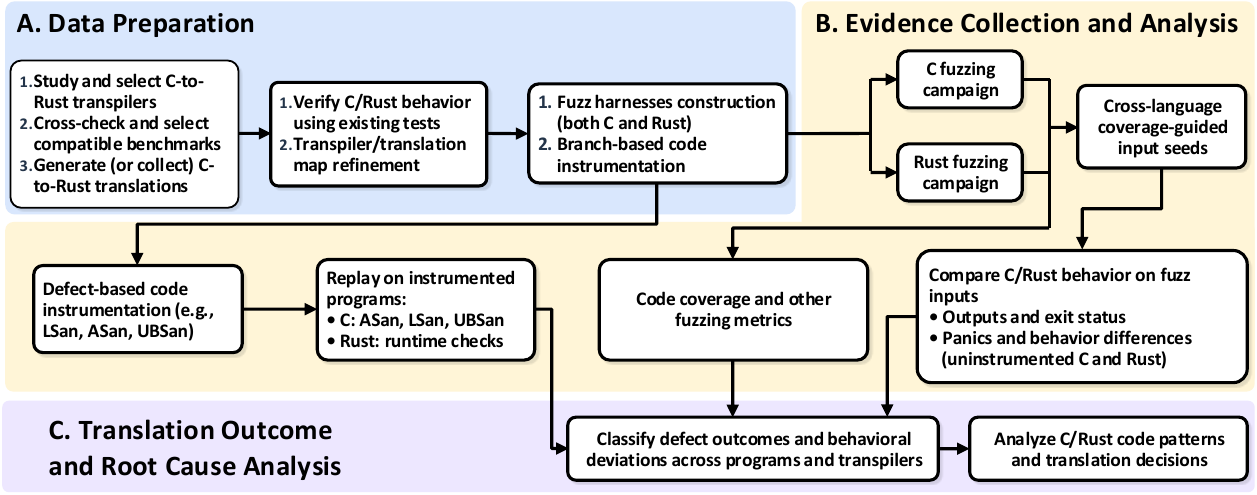}
\caption{Overview of the study. We select published C-to-Rust translations, generate inputs independently for C and Rust, replay the combined inputs, and classify defect outcomes and behavioral deviations from the corresponding operations.}
\label{fig:pipeline}
\end{figure*}
\label{sec:intro}

C is widely used in systems software, but its manual memory management leads to memory safety vulnerabilities~\cite{wu2025security,li2024translating}. Rust prevents several classes of memory safety violations in safe code~\cite{xu2021memory,zhuang2025don}. Manually rewriting C code in Rust takes considerable effort~\cite{chen2026c}. Therefore, C-to-Rust transpilers aim to automate the migration process~\cite{c2rust,nitin2025c2,eniser2024towards,zhou2026sactor,shiraishi2026smartc2rust,11672907}. Such a migration requires significant degree of program comprehension, because a transpiler has to correctly interpret the semantics of the C source, including ownership, lifetimes, and error handling. The transpiled Rust program is expected to preserve the defined behavior of the C source. Safety-oriented approaches should also improve the original program's safety.

C2Rust~\cite{c2rust} is designed to preserve semantic equivalence instead of eliminating unsafe features~\cite{wu2025security}. C2SaferRust~\cite{nitin2025c2} and PR2~\cite{gao2026raw} aim to improve safety through rewriting, where C2SaferRust refactors the output of C2Rust into safer Rust and PR2 rewrites raw pointers into safer constructs. SACTOR~\cite{zhou2026sactor} aims at correct and idiomatic Rust, and SmartC2Rust~\cite{shiraishi2026smartc2rust} targets safety and equivalence. We examine each approach against its own objective, since not every transpiler claims to eliminate existing defects or to produce completely safe Rust code. These approaches commonly assess safety through reductions in unsafe constructs and validate translations through compilation and existing tests. However, these measures alone do not establish safety improvement or semantic preservation. Studies show that refactoring can preserve or introduce defects even when the number of unsafe constructs falls~\cite{chen2026c}, and Rust permits a leak in safe code~\cite{rustref_notunsafe}.

While previous studies have identified retained and introduced defects based on known vulnerability triggers~\cite{wu2025security,chen2026c} or by generating additional inputs~\cite{hassnain2026retest,parrillo2026llm,li2024translating}, to the best of our knowledge, none have systematically detected memory safety violations and memory leaks in both C and Rust programs, accounted for panics separately, and classified defects by their origin. It therefore remains unclear how the outcomes of existing C defects and newly introduced Rust defects relate to behavioral preservation.

In this paper, we analyze the original C programs used by each translation approach and their corresponding Rust implementations. We execute both C and Rust programs on the same test and fuzzing inputs to detect runtime defects and behavioral deviations. We examine the corresponding operations in both implementations to distinguish retained from introduced defects, without treating every behavioral deviation as a defect. Runtime defect detection and behavioral comparison provide complementary insights, as 976 executions exhibit a defect in Rust but no identified defect in C, despite matching in standard output and exit status. We further conduct root cause analysis to identify the translation decisions responsible for the observed defects and behavioral deviations.
To this end, we study a set of representative C-to-Rust transpilers and aim to answer the following research questions.
\begin{itemize}[leftmargin=*]
  \item \textbf{RQ1. Defect Preservation and Elimination.}
    Given that improving memory safety is a primary motivation for migrating C programs to Rust, we first investigate the outcomes of existing defects after translation. Specifically, 
    \textit{RQ1.1.} Which types of defects in C programs persist, are eliminated, or are transformed after translation to Rust? We then investigate whether these outcomes are influenced by the choice of program or transpiler. 
    \textit{RQ1.2.} How do these outcomes vary across different programs and transpilers?
  \item \textbf{RQ2. Defect Introduction and Behavioral Deviations.}
    While translation may eliminate existing defects, it may also introduce new ones.
    \textit{RQ2.1.} What types of new defects are introduced during C-to-Rust translation? To understand the prevalence of these defects, we ask
    \textit{RQ2.2.} How frequently do these defects occur across different programs and transpilers? Since defect outcomes alone may not reflect whether the original program behavior is preserved, we further investigate
    \textit{RQ2.3.} What relationships exist between defects in C and Rust and their behavioral deviations?
  \item \textbf{RQ3. Root Cause Analysis.}
    To understand the underlying reasons for the observed defect outcomes, we examine both the original C programs and their corresponding Rust implementations.
    \textit{RQ3.1.} Which C language features and code structures are associated with the preservation, elimination, or introduction of defects? We also investigate the role of translation decisions in these outcomes.
    \textit{RQ3.2.} Which translation decisions and generated Rust code patterns are associated with defects and behavioral deviations?
    Finally, to gain insights into the conditions under which transpilers succeed, we ask \textit{RQ3.3.} Which C code patterns are associated with translations that eliminate or prevent existing defects without introducing new detected defects?
\end{itemize}

In this study, we evaluate 64 C programs from five benchmarks and their published Rust implementations, including 261 automated translations from eight transpilers and seven human-written uutils implementations, without modifying their source code. Our main contributions are as follows.
\begin{itemize}[leftmargin=*]
\item \textbf{Outcomes of existing C defects.} We characterize how translation retains, eliminates, or transforms defects. Only 59 of 229 defect cause and Rust implementation pairs result in defect elimination or prevention without a panic.
  \item \textbf{Introduced defects and behavioral deviations.} We relate defects to behavioral deviations across 117,721 executions. Safety-oriented C2SaferRust and PR2 account for 19 of 20 introduced memory safety and memory management defect causes. Behavioral comparison misses some defects.
  \item \textbf{C code patterns and translation decisions.} We link eight recurring patterns to defect outcomes and examine translation decisions behind introduced defects and 160 behavioral deviation causes. We advise developers and users.
\end{itemize}

\para{Artifact availability} The artifacts and detailed results of our study are publicly available at~\url{https://anonymous.4open.science/r/C2Rust-4BF8/}.

\section{Background}
\label{sec:background}
Rust prevents several classes of memory safety violations in safe code. Ownership and borrowing rules are checked at compile time, and runtime checks such as bounds checks prevent out-of-bounds accesses by panicking~\cite{xu2021memory,zhuang2025don}. These guarantees rely on the soundness of underlying unsafe code, which the compiler does not fully verify~\cite{rustref_undefined,cui2024unsafe,chen2026culpa}. Translations often retain unsafe operations~\cite{emre2021translating}, and violations of safety requirements at the interface between C and Rust can cause memory safety violations~\cite{mccormack2024study}. Memory leaks and panics can also occur in safe Rust without violating memory safety~\cite{zhuang2025don,rustref_notunsafe}. Moreover, a runtime check may prevent an invalid operation without correcting the underlying faulty computation~\cite{zhuang2025don,chen2026c}. Following studies of Rust defects~\cite{xu2021memory,qin2024understanding}, we distinguish memory safety violations from memory management, numeric and other defects. We evaluate behavioral preservation separately, since matching observable behavior does not imply the absence of runtime defects, and deviations do not necessarily indicate defects in Rust, particularly when C executions exhibit undefined behavior.

\begin{figure*}[t]
\centering
\begin{subfigure}[t]{0.325\textwidth}
\begin{lstlisting}[style=cstyle,showlines=true,basicstyle=\ttfamily\fontsize{7}{8}\selectfont]
if (nonempty(*string)) {
  input = *string;
  (@\hlc{removespaces(input)}@);
  if ((aliasptr =
       (@\hlc{aliaslookup(input)}@))) {
    if (usefree){
      free(*string);
      *string =
        dupstr(aliasptr->definition);
    }
  }
}


\end{lstlisting}
\caption{Original C code}
\end{subfigure}\hfill
\begin{subfigure}[t]{0.325\textwidth}
\begin{lstlisting}[style=ruststyle,showlines=true,basicstyle=\ttfamily\fontsize{7}{8}\selectfont]
let mut aliasptr:
    Option<Box<wantalias>> = None;
aliasptr = aliaslookup(
    input.as_mut_ptr()).as_mut()
    .map(|ptr| (@\hlc{Box::from\_raw(ptr)}@));
if let Some(ref alias) = aliasptr {
    if usefree != 0 {
        free(*string as *mut c_void);
        *string =
        dupstr((*alias).definition);
    }
}


\end{lstlisting}
\caption{Published PR2 translation}
\end{subfigure}\hfill
\begin{subfigure}[t]{0.325\textwidth}
\begin{lstlisting}[style=ruststyle,showlines=true,basicstyle=\ttfamily\fontsize{7}{8}\selectfont]
impl AliasList {
  fn lookup(&self, input: &str)
      -> Option<(@\hlc{\&WantAlias}@)> {
    self.0.iter()
        .find(|a| a.name == input)
  }
}
if let Some(alias) =
    aliases.lookup(input) {
  if usefree {
    *string =
      alias.definition.clone();
  }
}
\end{lstlisting}
\caption{Manually written Rust alternative}
\end{subfigure}
\caption{Incorrect ownership conversion in PR2's translation of \prog{units}. Part (a) performs unbounded memory access and returns a borrowed entry from the global alias list. Part (b) retains the invalid access and takes ownership of the entry, potentially freeing an entry still in the list. Part (c) returns a reference in a hand-written Rust implementation outside the dataset.}
\label{fig:motivating}
\end{figure*}

\section{Motivating example}
In the C program of Figure~\ref{fig:motivating}, the global alias list of \prog{units} owns every entry, and the pointer \texttt{aliaslookup} returns is only borrowed. PR2 represents this pointer as the owning Rust type \texttt{Option\textless{}Box\textless{}wantalias\textgreater{}\textgreater{}} through \texttt{Box::from\_raw}, which takes ownership of memory it does not own~\cite{mccormack2024study}. The drop at the end of the function frees an entry the global list still owns, and a later lookup reads it. AddressSanitizer reports a use after free on 14 inputs, where C reports no use after free. A measure that counts unsafe constructs records the rewrite as safer code, although it introduces a memory safety defect. PR2 also retains the unbounded memory access in \texttt{removespaces}, which can read before the line buffer. Part (c) returns a reference, which preserves the ownership relationship. A transformation intended to improve safety introduces a use after free, because the translation misinterprets the C source's ownership semantics.

\section{Study Design and Methodology}
\label{sec:approach}

This section provides an overview of the main stages of our study to address our research questions, as shown in Figure~\ref{fig:pipeline}. The stages are data preparation, evidence collection and analysis, and translation outcome and root cause analysis.

\subsection{Data Preparation}
\label{sec:prep}

\para{Transpilers and programs}
We select C-to-Rust transpilers that publish translations of complete C programs and cover the rule-based, LLM-based and agent-based approaches of Section~\ref{sec:related}. They are C2Rust~\cite{c2rust}, Laertes~\cite{emre2021translating}, C2SaferRust~\cite{nitin2025c2}, SmartC2Rust~\cite{shiraishi2026smartc2rust}, SACTOR~\cite{zhou2026sactor}, ACTOR~\cite{11672907}, PR2~\cite{gao2026raw} and RustMap~\cite{cai2025rustmap}. The translations of C2Rust, Laertes, C2SaferRust, SmartC2Rust and ACTOR come from the TRACTOR artifact~\cite{actor_repository}. The ACTOR translations come from two coding agents, Claude Code with Claude Opus 4.7 and a 1 million token context window, and Codex with GPT-5.4. For CoreUtils, we use the Claude Code translations generated by Tadesse et al.~\cite{tadesse2026artifact} using prompts adapted from ACTOR~\cite{11672907}, and we add uutils~\cite{uutils}, a human-written Rust implementation of the same utilities. We include uutils as a point of comparison and do not treat its defects as introduced by automated translation. We examine behavioral preservation across all transpilers and interpret the safety findings according to the objective of each approach.

The dataset has 64 C programs: 44 from the TRACTOR Test-Corpus~\cite{tractor} that accept standard input, seven CRUST-Bench libraries~\cite{khatry2025crust} translated completely by SACTOR, seven GNU CoreUtils programs~\cite{tadesse2026code}, five GNU programs from PR2, and the bzip2 compression path of RustMap, whose decompression and integrity test functions are unimplemented. Table~\ref{tab:selection} reports program selection and exclusions. Without modifying their source, we keep translations that compile, pass applicable existing C and Rust tests, and accept test inputs, leaving 268 Rust implementations (Table~\ref{tab:translations}). The PR2 artifact's test command does not always check expected output, and passing tests does not establish behavioral equivalence.

\begin{table}[tbp]
\centering
\caption{Selection of the evaluated programs of TRACTOR, CRUST-Bench, PR2 and RustMap. The rows between the first and the last of a group count the excluded cases.}
\label{tab:selection}
\scriptsize
\begin{tabular}{@{}lr@{}}
\toprule
Selection step & Count \\
\midrule
\multicolumn{2}{@{}l}{\textit{TRACTOR public corpus}} \\
Published test cases & 344 \\
Library test cases with no input reading main & 231 \\
No published translation that builds and passes every public vector & 41 \\
C program does not pass its own vectors in our build & 15 \\
Reads no standard input & 12 \\
Reads standard input only with command-line arguments & 1 \\
\textbf{Evaluated programs} & \textbf{44} \\
\midrule
\multicolumn{2}{@{}l}{\textit{SACTOR translations of CRUST-Bench}} \\
Published translations & 50 \\
Not translated completely & 42 \\
Fails the benchmark test & 1 \\
\textbf{Evaluated programs} & \textbf{7} \\
\midrule
\multicolumn{2}{@{}l}{\textit{PR2 artifact}} \\
Published crates & 29 \\
No corresponding C source in the published repository & 6 \\
Module files absent from the released revision & 14 \\
Test drivers & 2 \\
Input only as arguments & 1 \\
Ends abnormally in every test run & 1 \\
\textbf{Evaluated programs} & \textbf{5} \\
\midrule
\multicolumn{2}{@{}l}{\textit{RustMap artifact}} \\
Published translations & 125 \\
Rosetta Code tasks that read no standard input and open no file & 124 \\
\textbf{Evaluated programs} & \textbf{1} \\
\bottomrule
\end{tabular}
\end{table}

\para{Fuzz harness construction}
For each program of CoreUtils and CRUST-Bench, we construct a C harness and a Rust harness shared by its translations. Both decode each fuzz input through the same format of named fields and apply the same steps and limits. On CoreUtils the decoded inputs are the command-line arguments, standard input, files of a working folder and environment variables, and on CRUST-Bench they are a sequence of library function calls with decoded arguments. We fuzz TRACTOR, PR2 and RustMap directly, since their programs read standard input or a file themselves. Each harness calls the real entry point, copies no program or translation code, installs no signal handler and passes every input without filtering. It controls only the temporary working folder and runtime on CoreUtils and its own buffer sizes on CRUST-Bench. We exclude confirmed harness artifacts, and no runtime report occurs in harness code.

We generate the harnesses with Claude Opus 5.5, model identifier \texttt{claude-opus-5-5}, using a prompt that requires a single JSON object validated by a parser. The prompt also requests a converter that turns each kept test into a harness input for the seed corpus of both campaigns. We validate the generated harnesses by running each kept test directly and through the harness and comparing standard output, exit status and written files. On CRUST-Bench the C harness must print every value the test driver asserts and the Rust harness must print the same lines with the same exit status. When a test fails, we reprompt at most once per test to repair the harness, converter or both, preserving previously passing tests. We accept harnesses only when every kept test agrees. Of 14 programs, seven from each benchmark, 12 pass with the first prompt. The others require one repair for \prog{tail} and two for \prog{truncate}. The procedure never changes translated code.

\subsection{Evidence Collection and Analysis}
\label{sec:evidence}

\para{Fuzzing campaigns and cross-language inputs}
We fuzz each C program and each of its Rust implementations independently with AFL++~\cite{fioraldi2020afl++} for one hour. Each campaign starts from the same initial tests on builds without optimization, and we reduce each saved corpus with \texttt{afl-cmin}. Independent campaigns may explore different paths when translation changes control flow or adds runtime checks~\cite{zhuang2025don}. We execute the union of original tests and inputs from C and Rust campaigns on the C program and each Rust implementation, yielding 12,488 TRACTOR, 729 CRUST-Bench, 18,195 CoreUtils, 6,508 PR2 and 89 RustMap inputs. We call original inputs \textit{test inputs} and generated inputs \textit{fuzzing inputs}, and record which input source exposes each cause.

\para{Runtime defect detection}
We replay the combined inputs on instrumented builds of every C program and every Rust implementation. For C we enable AddressSanitizer~\cite{serebryany2012addresssanitizer}, UndefinedBehaviorSanitizer~\cite{llvmubsan} and LeakSanitizer~\cite{llvmleaksanitizer}, and for Rust AddressSanitizer, leak detection, overflow checks~\cite{rustref_notunsafe} and debug assertions, which check some preconditions of unsafe standard library functions~\cite{rustref_undefined,cui2024unsafe,chen2026culpa}. For both languages, MemorySanitizer~\cite{stepanov2015memorysanitizer}, and Valgrind~\cite{nethercote2007valgrind} on builds without sanitizers, report the use of an uninitialized value. We require both reports, because MemorySanitizer can give a false report when a C library function that it does not support sets the value~\cite{stepanov2015memorysanitizer}, while Valgrind checks the code of the C library as well. A sanitizer report counts only when its backtrace contains a frame of the program's own code. We record Rust panics separately, because a panic may prevent an unsafe operation but may also end an execution that C handles~\cite{chen2026c}. We do not apply Miri, since many translations use foreign-function calls it does not support~\cite{wu2025security,chen2026c}. The runtime detectors of C and Rust identify different classes of defects~\cite{chen2026c}, so we inspect the corresponding operations in both implementations. To examine whether outcomes depend on the Rust build profile, we replay triggering inputs on default release builds and release builds with overflow checks enabled.

\para{Behavioral comparison}
Prior studies have identified behavioral differences that runtime defect detectors fail to detect~\cite{li2024translating,chen2026c,zhuang2025don}. We execute the combined inputs on builds without sanitizers and record standard output, exit status and standard error. For the reported analysis, a \textit{behavioral deviation} is a difference between C and Rust in standard output or exit status. We do not use C as a correctness reference when it has undefined behavior, terminates abnormally or reaches the time limit without naming an operation, or when repeated executions of C or Rust differ in standard output or exit status. We call the remaining executions \textit{comparable}. For executions with identified C defects, we record behavioral agreement without assuming C's correctness. We exclude 3 CoreUtils runs printing build paths and 1 PR2 run printing current time.

\subsection{Translation Outcome and Root Cause Analysis}
\label{sec:rootcause}

\para{Reported locations, causes, and units}
For each C program and each Rust implementation we group reports by the source location of the first stack frame in the program's own code, and panics by their reported location. We inspect each group, a \textit{reported location}, for the faulty operation. A \textit{defect cause} is a distinct faulty operation in one C program or one Rust implementation that explains the associated reports. An \textit{execution}, or run, is one input on one Rust implementation, and a \textit{pair} is a C defect cause with one Rust implementation of the same program. A \textit{root cause of a deviation} is the faulty operation or implementation difference that explains a set of deviating executions. Each deviating execution is assigned to at most one root cause, and a combination of existing defect causes is not counted as an additional defect cause. We assign each reported location to a defect category of Table~\ref{tab:defclass}, which follows Qin et al.~\cite{qin2024understanding}, Xu et al.~\cite{xu2021memory}, Chen et al.~\cite{chen2026c}, Wu et al.~\cite{wu2025security} and MITRE CWE~\cite{mitre_cwe}. We exclude six diagnostic types that report a violated library or language requirement with no memory access. Their exclusion limits the scope of our defect counts and does not establish the correctness of the corresponding operations. An execution whose C side reports an offset applied to a null pointer is undefined in C, and it is excluded from the comparison.

\para{Defects in the C operation}
We count a C defect only when a runtime detector reports it, and scripts apply the same rules to every program. Reports of AddressSanitizer, UndefinedBehaviorSanitizer and LeakSanitizer count, except the six excluded diagnostic types and a segmentation fault reported alone. The use of an uninitialized value counts when MemorySanitizer and Valgrind both report it on the same input and agree on the program function that uses the value or on the function that creates it. An integer division that ends the run, such as a division by zero, counts when MemorySanitizer and Valgrind both report it on the same input and at the same line of the program. We call a report that counts under these rules, or a Rust panic, a \textit{runtime report}. We read the source code at each reported location to identify the cause and to group the reports that share it, and source code inspection does not add a C defect. When no detector reports a defect on an input, the C program has no identified defect on that input, which does not establish that it is correct. When C has a defect on an input, we examine whether the Rust implementation exhibits that defect, does not exhibit it, or has another defect. We do not use C's output on such inputs to assess Rust correctness.

\para{Classification of translation outcomes}
For RQ1, we locate each C cause in every corresponding Rust implementation and examine its behavior on the triggering inputs. Where a pair has several outcomes, we take the first applicable outcome in the following order: \textit{retained}, \textit{prevented with a panic}, \textit{masked}, \textit{prevented without a panic}, \textit{removed}, and \textit{not reached}, as defined in Table~\ref{tab:defclass}. We distinguish prevention with a panic from removal because a panic can prevent an invalid operation without correcting the original faulty computation. We call a C defect \textit{transformed} when Rust panics or masks it. For RQ2, we inspect the corresponding operations to classify each Rust cause as \textit{introduced} or, for the independent uutils implementation, \textit{absent from C}, rather than inferring its origin from which implementation reports an error.

\para{Root cause analysis}
For RQ3, we inspect the C and Rust code behind each defect and behavioral deviation. We group the existing C defect causes by their code patterns and examine the translation decisions associated with their outcomes. For each behavioral deviation cause, we identify the translation decision that explains it. A cause is a \textit{semantic defect} when it violates a documented requirement and a \textit{discrepancy} when it is within an allowed variation, and we keep it apart when it involves undefined behavior in C on the triggering inputs.

\section{Results and Discussion}
\label{sec:results}
\subsection{Experimental Setup}
\label{sec:setup}
We run 332 fuzzing campaigns in Docker containers on a server with two Intel Xeon Gold 6226R processors and 32 physical cores. Compared with the existing tests, the input pool increases average branch coverage in C from 84.3\% to 89.3\% for TRACTOR, from 75.7\% to 79.9\% for CRUST-Bench, from 56.4\% to 75.4\% for CoreUtils, and from 45.0\% to 58.0\% for PR2, while coverage remains at 87.4\% for the RustMap compression code. In Rust, average branch coverage increases from 75.9\% to 90.8\% for TRACTOR, from 67.5\% to 71.5\% for CRUST-Bench, from 43.4\% to 61.6\% for CoreUtils, and from 56.1\% to 58.6\% for RustMap. Branch coverage is measured against each implementation's own branches, on the main files of the CoreUtils programs and on all files elsewhere, and programs without a branch are excluded from the averages. We report no Rust branch coverage for PR2, because the Rust toolchain used for its translations, \texttt{nightly-2023-09-05}, does not support branch coverage.

\subsection{\textbf{RQ1.} Defect Preservation and Elimination}
\label{sec:rq1}

\para{RQ1.1 Outcomes of the existing C defects}
The 93 identified C defect causes form 229 pairs with their corresponding Rust implementations. Only 59 of these pairs, or 25.8\%, have their original defect removed or prevented without a panic, including the one pair of uutils. Table~\ref{tab:famout} gives the outcome of every pair by the defect category of the original C operation.

The outcome distribution differs by C defect category. Of the 67 buffer overflow pairs, 28 retain the original defect. Most integer and other numeric pairs are prevented with a panic or masked, since Rust checks or defines operations that C leaves undefined. Of the 63 pairs prevented with a panic, an overflow check fires in 40 and a bounds check in 16. Translations that retain explicit memory management can preserve lifetime defects and memory leaks. Of the 12 use-after-free or invalid-free pairs, 7 retain the original defect, as do 15 of the 17 memory leak pairs. None of these defects is prevented or masked. Most uninitialized memory access pairs are removed or prevented without a panic, since Rust often sets the variable when it is declared. PR2 aims to replace raw pointers with safer constructs, and 27 of 47 pairs of its five GNU programs retain the original defect, while 4 are removed. For C2Rust, designed to preserve semantic equivalence, retaining a C defect does not by itself contradict the objective of the approach. We classify the aborting panic on the violated \texttt{assume()} statement of \prog{uniq} as a panic outcome of the original cause, not as an introduced defect, unlike Chen et al.~\cite{chen2026c}.

\begin{figure}[t]
\centering
\includegraphics[width=\columnwidth]{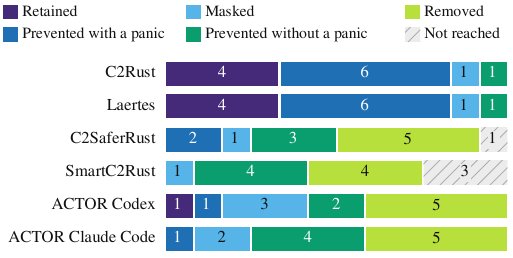}
\caption{Outcomes of 12 C defect causes identified in 11 of 26 TRACTOR programs translated by all six sets of translations. Each bar shows the outcomes of the same 12 causes for one set of translations. Labels give the number of causes.}
\label{fig:matched}
\end{figure}

\para{RQ1.2 Variation across programs and transpilers}
Table~\ref{tab:catbench} gives the outcomes across all five benchmarks. RustMap contributes no pair because we identify no C defect in its evaluated program. All six sets of TRACTOR translations cover 26 common C programs. We identify 12 C defect causes in 11 of these programs. Figure~\ref{fig:matched} compares the outcomes of these same 12 defect causes across the six sets of translations. C2Rust and Laertes each retain four of the 12 and remove or prevent one without a panic, while each of the other four sets retains at most one and removes or prevents between seven and nine. With only 12 shared causes these differences do not establish a ranking, and our result for C2SaferRust agrees with the report of Chen et al.~\cite{chen2026c} that LLM-based approaches mitigate more original bugs than static analysis-based tools. On TRACTOR, 50 of the 166 pairs are prevented with a panic.

\para{Dependence on the build profile}
All 27 TRACTOR integer overflow pairs prevented with a panic change outcome on at least one input in the default release build, since the evaluated arithmetic operations wrap without overflow checks~\cite{wu2025security} and 22 of them move from prevention with a panic to masking, 3 to a memory error and 2 to a timeout. In a release build with overflow checks, only one input of one pair changes outcome. Prevention through a runtime check therefore does not correct the original faulty computation, and a defect prevented during evaluation with overflow checks may exhibit a different outcome in a release build.

\begin{table}[t]
\centering
\footnotesize
\caption{Outcomes of 229 C defect cause and Rust implementation pairs by defect category. Ret.\ denotes retained, Panic prevented with panic, Mask masked by defined Rust behavior, Check prevented without panic, Rem.\ removed, and NR not reached. Bold marks row-wise modal outcomes.}
\label{tab:famout}
\setlength{\tabcolsep}{2.6pt}
\begin{tabular}{@{}lrrrrrrr@{}}
\toprule
C category & Ret. & Panic & Mask & Check & Rem. & NR & Total \\
\midrule
Buffer overflow & \textbf{28} & 16 & 0 & 10 & 12 & 1 & 67 \\
Use after free or invalid free & \textbf{7} & 0 & 0 & 0 & 5 & 0 & 12 \\
Uninitialized memory access & 3 & 2 & 0 & 6 & \textbf{16} & 0 & 27 \\
Memory leak & \textbf{15} & 0 & 0 & 0 & 2 & 0 & 17 \\
Integer or other numeric & 3 & \textbf{43} & 38 & 1 & 0 & 11 & 96 \\
Invalid stack allocation & 0 & 0 & 0 & 0 & \textbf{5} & 0 & 5 \\
Reachable unreachable point & 0 & \textbf{2} & 0 & 0 & \textbf{2} & 0 & 4 \\
Null pointer dereference & \textbf{1} & 0 & 0 & 0 & 0 & 0 & 1 \\
\midrule
Total & 57 & \textbf{63} & 38 & 17 & 42 & 12 & 229 \\
\bottomrule
\end{tabular}
\end{table}

\begin{rqsummary}[Answer to RQ1.]
Only 59 of the 229 pairs of a C defect cause and a Rust implementation have their original defect removed or prevented without a panic. Most integer and other numeric pairs panic or are masked, while most lifetime and memory leak pairs are retained. The outcome also differs across the Rust implementations of the same programs, and prevention with a panic depends on the build profile.
\end{rqsummary}

\subsection{\textbf{RQ2.} Defect Introduction and Behavioral Deviations}
\label{sec:rq2}

\para{RQ2.1 Types of introduced defects}
Across the five benchmarks, we identify 56 introduced defect causes with runtime reports in automated translations, including 16 memory safety violations and four memory leaks. The human-written uutils implementations have 20 causes absent from C. RQ2.3 additionally examines defects identified through source code analysis of behavioral deviations.

Table~\ref{tab:rq2cat} gives the 76 causes, introduced or absent from C, by category, by implementation and by specific type, under the defect categories of previous Rust studies~\cite{qin2024understanding,xu2021memory}. Among the other defects, 22 of the 24 causes of incorrect error handling are a failed write to standard output that ends the program instead of being reported, and 15 of the 21 causes of incorrect input parsing are a panic on a command-line argument that is not valid UTF-8. We distinguish memory safety violations from panics that prevent them. In the RustMap translation of bzip2, the fallback sort computes an out-of-bounds index, but Rust panics before accessing memory outside the array. We therefore classify this cause under other defects. Similarly, a panic on a violated unsafe precondition does not by itself establish a memory safety violation.

Table~\ref{tab:translations} gives these causes per set of translations. Despite their safety objectives, C2SaferRust and PR2 account for 19 of the 20 introduced memory safety and memory management causes, which shows that rewriting C-style code into safer Rust constructs can itself introduce memory defects. Their evaluated programs differ from those of the other transpilers, so these counts do not show that the two approaches are generally less safe. The 20 causes of the human-written uutils implementations all carry a runtime report, and none is a memory safety violation. The one introduced memory safety cause outside C2SaferRust and PR2 is an invalid release in the RustMap translation of bzip2, and MemorySanitizer and Valgrind report the uninitialized value behind it on all 89 inputs. Source code inspection places 19 of the 20 introduced memory safety and memory management causes inside an unsafe block or function. The remaining cause lies in a safe statement of a function containing an unsafe block elsewhere. An earlier incorrect unsafe operation can invalidate the assumptions of later safe code, so these findings describe where the faulty operations are written and do not establish a safety property of the program. Chen et al.~\cite{chen2026c} report eight additional bugs in C2SaferRust translations over 105 Juliet programs, and our 22 causes in four CoreUtils programs show that introduced defects also occur in larger utility programs.

\para{RQ2.2 Frequency across programs and transpilers}
Table~\ref{tab:translations} reports the defect frequency of each set of translations. Among the CoreUtils translations, C2SaferRust has the highest frequency of introduced defect reports. On the same four programs, C2SaferRust introduces 22 causes, with a report in 67.6\% of its comparable executions on fuzzing inputs, while Claude Code introduces 7 causes, with a report in 17.5\%. On TRACTOR no set adds more than 3 causes. The corresponding shares for SACTOR, PR2 and RustMap are 0.2\%, 8.2\% and 100\%, respectively, and that of uutils is 1.3\%. These measures describe each set on its own programs and do not establish whether automation or program size affects the frequency.

\begin{table}[h]
\centering
\caption{Translation selection and defect frequency. Pub., Built, Passed and Eval. count published, successfully built, test-passing and evaluated Rust implementations, respectively. Causes counts defect causes introduced or absent from C, and Affected the programs with at least one such cause. Share is the percentage of comparable executions on fuzzing inputs with a runtime report of one of these causes.}
\label{tab:translations}
\footnotesize
\setlength{\tabcolsep}{1.7pt}
\begin{tabular}{@{}lrrrrrrr@{}}
\toprule
 & \multicolumn{4}{c}{Translation selection} & \multicolumn{3}{c}{Defect frequency} \\
\cmidrule(lr){2-5}\cmidrule(l){6-8}
Rust implementations & Pub. & Built & Passed & Eval. & Causes & Affected & Share (\%) \\
\midrule
\multicolumn{8}{@{}l}{\textit{TRACTOR}} \\
ACTOR Claude Code & 110 & 109 & 54 & 41 & 1 & 1 & $<$0.1 \\
ACTOR Codex & 109 & 109 & 51 & 39 & 1 & 1 & 0.1 \\
C2Rust & 58 & 56 & 55 & 44 & 0 & 0 & 0.0 \\
Laertes & 58 & 55 & 54 & 43 & 0 & 0 & 0.0 \\
C2SaferRust & 59 & 54 & 41 & 35 & 2 & 1 & 2.5 \\
SmartC2Rust & 110 & 48 & 39 & 31 & 3 & 3 & 0.2 \\
\midrule
\multicolumn{8}{@{}l}{\textit{CRUST-Bench}} \\
SACTOR & 50 & 8 & 7 & 7 & 1 & 1 & 0.2 \\
\midrule
\multicolumn{8}{@{}l}{\textit{CoreUtils}} \\
C2Rust & 7 & 7 & 7 & 7 & 7 & 7 & 18.5 \\
C2SaferRust & 7 & 7 & 4 & 4 & 22 & 4 & 67.6 \\
Claude Code & 7 & 7 & 4 & 4 & 7 & 4 & 17.5 \\
uutils & 7 & 7 & 7 & 7 & 20 & 7 & 1.3 \\
\midrule
\multicolumn{8}{@{}l}{\textit{GNU programs}} \\
PR2 & 29 & 9 & 9 & 5 & 9 & 4 & 8.2 \\
\midrule
\multicolumn{8}{@{}l}{\textit{bzip2}} \\
RustMap & 125 & 1 & 1 & 1 & 3 & 1 & 100.0 \\
\bottomrule
\end{tabular}
\end{table}

\begin{table}[h]
\centering
\caption{Classification of defects and translation outcomes. Blocks A and F follow Table 2 of Qin et al.~\cite{qin2024understanding} and the memory safety consequences of Xu et al.~\cite{xu2021memory}, with corresponding CWE entries~\cite{mitre_cwe}. Block D follows Wu et al.~\cite{wu2025security} and Chen et al.~\cite{chen2026c}. The grouping in A and the labels in B and C are ours.}
\label{tab:defclass}
\fontsize{6.3}{7.1}\selectfont
\setlength{\tabcolsep}{3pt}
\renewcommand{\arraystretch}{0.94}
\begin{tabularx}{\columnwidth}{@{}lX@{}}
\toprule
\textbf{Category / label} & \textbf{Definition} \\
\midrule
\multicolumn{2}{@{}l}{\textit{A. Defect category}} \\
Memory safety & Invalid memory access or representation, use after free, double free or invalid free \\
Memory management & Unreleased memory (CWE-401), which is not in itself unsafe in Rust~\cite{rustref_notunsafe} \\
Numeric & Arithmetic, shift, division and conversion defects, classified by the faulty operation~\cite{wu2025security,qin2024understanding,mitre_cwe} \\
Other defects & Remaining confirmed faults, including violated preconditions and out-of-bounds indices stopped before invalid access~\cite{qin2024understanding,pan2024lost} \\
No identified defect & No defect identified at the examined operation. This does not establish correctness \\
\midrule
\multicolumn{2}{@{}l}{\textit{B. Origin}} \\
Introduced & The translation adds a faulty operation or its C counterpart has no defect \\
Absent from C & A fault in an independent Rust implementation with no corresponding C defect \\
\midrule
\multicolumn{2}{@{}l}{\textit{C. Translation decision}} \\
Memory access representation & Extent, indexing and copy bounds \\
Ownership and resources & Lifetime, aliasing, allocator and ownership \\
Data representation and interfaces & ABI, FFI, types and string contracts \\
Numeric semantics & Overflow, signedness and type conversions \\
Input interpretation & Accepted byte formats and parsing \\
Error handling & Failure reporting and recovery \\
Control flow and state & Condition, loop and state correspondence \\
Runtime and system interaction & Standard I/O, signals, buffering and OS behavior \\
\midrule
\multicolumn{2}{@{}l}{\textit{D. Outcome of the original C defect}} \\
Retained & The operation reports the same kind of defect \\
Prevented with a panic & A check prevents the operation through a panic \\
Masked & Defined Rust arithmetic replaces undefined C behavior without correcting the computation \\
Prevented without a panic & A check or recovery avoids the operation without a panic \\
Removed & The operation is absent or no longer faulty \\
Not reached & Execution bypasses the operation \\
\midrule
\multicolumn{2}{@{}l}{\textit{E. Runtime report and termination}} \\
ASan/LSan/UBSan report & A sanitizer detects the operation \\
MSan and Valgrind report & Both detect the operation on the same input \\
Panic & A Rust panic terminates execution \\
Signal & A signal terminates execution without a sanitizer report \\
Timeout & Execution exceeds the time limit \\
Runtime abort & Rust aborts without a panic, e.g., on an I/O safety violation \\
\midrule
\multicolumn{2}{@{}l}{\textit{F. Defect category of a runtime report}} \\
Buffer overflow & ASan buffer overflow, underflow or negative size, UBSan index out of bounds (CWE-121, CWE-122)~\cite{chen2026c} \\
Use after free & ASan heap use after free or stack use after return or scope (CWE-416)~\cite{chen2026c} \\
Double free or invalid free & ASan double free or release of an address never returned by the allocator (CWE-415, CWE-590)~\cite{chen2026c} \\
Uninitialized memory access & MSan and Valgrind report an uninitialized value \\
Memory leak & LSan leak (CWE-401)~\cite{wu2025security} \\
Integer overflow & UBSan signed overflow or Rust overflow panic (CWE-190)~\cite{wu2025security} \\
Other numeric issue & UBSan invalid shift, division by zero, out-of-range float-to-integer conversion or unsigned offset overflow, or Rust division by zero panic~\cite{wu2025security} \\
Other panic & Rust \texttt{panic!} or \texttt{unwrap} panic~\cite{chen2026c}, classified by cause in Table~\ref{tab:rq2cat} \\
Reachable unreachable point & UBSan unreachable program point \\
Null pointer dereference & UBSan null pointer load (CWE-476) \\
Invalid stack allocation & UBSan non-positive variable-length array bound or sanitizer stack overflow \\
Violated unsafe precondition & Rust unsafe precondition panic \\
Prevented out-of-bounds index & Rust index panic \\
Excluded diagnostics & Invalid \texttt{aligned\_alloc} size, excessive allocation size, \texttt{reallocarray} size overflow, zero or nonzero offset to NULL, and NULL passed to a non-null argument \\
\bottomrule
\end{tabularx}
\end{table}

\begin{table}[tbp]
\centering
\footnotesize
\caption{Defect causes introduced by automated translations (Auto.)\ or absent from C in uutils. Panic and Report count causes revealed by a panic or a sanitizer or Valgrind report, respectively. Prog.\ and Sets count distinct affected programs and sets of implementations, so their totals are not sums.}
\label{tab:rq2cat}
\scriptsize
\setlength{\tabcolsep}{2.1pt}
\begin{tabular}{@{}lrrrrrrr@{}}
\toprule
 & \multicolumn{2}{c}{Implementation} & \multicolumn{2}{c}{Detection} & \multicolumn{2}{c}{Affected} & \\
\cmidrule(lr){2-3}\cmidrule(lr){4-5}\cmidrule(lr){6-7}
Defect category & Auto. & uutils & Panic & Report & Prog. & Sets & Causes \\
\midrule
\multicolumn{8}{@{}l}{\textit{Memory safety}} \\
Buffer overflow & 9 & 0 & 0 & 9 & 5 & 2 & 9 \\
Double free or invalid free & 3 & 0 & 0 & 3 & 3 & 2 & 3 \\
Uninitialized memory access & 2 & 0 & 0 & 2 & 1 & 1 & 2 \\
Use after free & 2 & 0 & 0 & 2 & 2 & 2 & 2 \\
\multicolumn{8}{@{}l}{\textit{Memory management}} \\
Memory leak & 4 & 0 & 0 & 4 & 4 & 2 & 4 \\
\multicolumn{8}{@{}l}{\textit{Numeric}} \\
Integer overflow & 3 & 3 & 6 & 0 & 5 & 4 & 6 \\
Division by zero & 0 & 1 & 1 & 0 & 1 & 1 & 1 \\
\multicolumn{8}{@{}l}{\textit{Other}} \\
Incorrect error handling & 9 & 15 & 24 & 0 & 8 & 4 & 24 \\
Incorrect input parsing & 21 & 0 & 21 & 0 & 12 & 5 & 21 \\
Violated unsafe precondition & 2 & 0 & 2 & 0 & 2 & 1 & 2 \\
Incorrect conditions and logic & 0 & 1 & 1 & 0 & 1 & 1 & 1 \\
Prevented out-of-bounds index & 1 & 0 & 1 & 0 & 1 & 1 & 1 \\
\midrule
\textbf{Total} & \textbf{56} & \textbf{20} & \textbf{56} & \textbf{20} & \textbf{19} & \textbf{10} & \textbf{76} \\
\bottomrule
\end{tabular}
\end{table}

\begin{table}[tbp]
\centering
\footnotesize
\caption{Outcomes of existing C defects by benchmark. Causes counts distinct C defect causes and Pairs their combinations with Rust implementations. Ret.\ denotes retained, Panic prevented with a panic, Mask masked, Rem./Check removed or prevented without a panic, and NR not reached.}
\label{tab:catbench}
\setlength{\tabcolsep}{3.5pt}
\begin{tabular}{@{}lrrrrrrr@{}}
\toprule
Benchmark & Causes & Pairs & Ret. & Panic & Mask & \begin{tabular}[b]{@{}r@{}}Rem./\\Check\end{tabular} & NR \\
\midrule
TRACTOR & 33 & 166 & 30 & 50 & 27 & 51 & 8 \\
CRUST-Bench & 12 & 12 & 0 & 2 & 6 & 2 & 2 \\
CoreUtils & 1 & 4 & 0 & 2 & 0 & 2 & 0 \\
PR2 & 47 & 47 & 27 & 9 & 5 & 4 & 2 \\
RustMap & 0 & 0 & 0 & 0 & 0 & 0 & 0 \\
\bottomrule
\end{tabular}
\end{table}

\begin{figure}[t]
\centering
\includegraphics[width=\columnwidth]{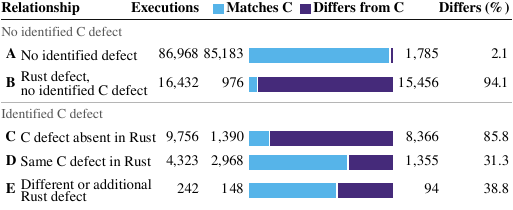}
\caption{Relationships between identified C and Rust defects across 117,721 executions. Each execution is classified once. Bars show proportions matching or differing from C in standard output and exit status. Labels give execution counts, and Differs (\%) gives percentages per relationship. Agreement under undefined C behavior does not establish correctness.}
\label{fig:relations}
\end{figure}

\para{RQ2.3 Relationships between the defects of C and Rust}
We relate the defect of the examined C operation to the defect of the corresponding Rust operation on the evaluated executions of the five benchmarks, which gives five relationships. \textit{A} is no identified defect on either side, \textit{B} a Rust defect with no identified C defect, \textit{C} an identified C defect absent in Rust with no other Rust defect, \textit{D} the same C defect in Rust and \textit{E} a different or additional Rust defect, where the original one may also remain. A C defect is identified when a runtime report establishes it. A Rust defect is identified when a runtime report establishes it, or when the Rust execution differs from C on a comparable execution in standard output or exit status and source code analysis confirms the cause. A panic that prevents the original C defect is the RQ1 outcome of that defect and not a new Rust defect. Table~\ref{tab:defclass} defines the defect categories and no identified defect.

We exclude four setup-related executions and 9,176 others: 6,560 with an excluded C diagnostic but no counted C defect, 1,367 where C terminates abnormally or reaches the time limit, and 1,249 with differing repeated executions. No input of \prog{cflow} is comparable because every input reports an excluded null-pointer offset diagnostic. Figure~\ref{fig:relations} classifies the remaining 117,721 executions, 101,079 from automated translations and 16,642 from uutils. Relationships A and B cover the 103,400 comparable executions, while C, D and E cover the 14,321 executions with an identified C defect, where behavioral agreement does not establish correctness.

First, matching behavior does not establish safety. Of the 16,432 executions of \textit{B}, 976 match C in standard output and exit status, all involving automated translations, so this comparison alone fails to expose some memory defects and other faulty operations. The RustMap translation of the bzip2 compression path illustrates the limitation of comparing only standard output and exit status. The translation passes the five existing artifact tests, but none of its compressed files on the 89 evaluated inputs can be decompressed normally. The artifact tests recover each compressed file with \texttt{bzip2recover} before decompressing it, and that file fails C bzip2's integrity test before recovery. On 79 of those inputs, standard output and exit status still match C. The compared observables must therefore reflect the functionality of the translated program.

Second, runtime defect detection alone misses some defects. A total of 4,157 comparable executions carry a Rust defect that only source code analysis establishes, and counting the runtime reports alone would place them under no identified defect on either side. In addition, 1,785 executions of \textit{A} differ from C, which our analysis attributes to a discrepancy within an allowed variation. The largest group of differing executions, 13,869, has an incorrect Rust operation of the other defects category against no identified C defect.

Third, the absence of an existing C defect in the Rust execution does not establish behavioral preservation. Behavioral differences in relationship C do not necessarily indicate translation defects, because a Rust runtime check may prevent a faulty operation in the original C program. Rust implementations that remove or prevent every C cause can still deviate on other comparable inputs, as RQ3.3 reports.

\para{Deviations that runtime defect detectors do not detect}
A deviation need not come with a runtime report. Of the 65 CoreUtils root causes of deviations, 40 are established by source code analysis with no report of the cause itself, 18 carry a runtime report and 7 end with a signal, a runtime abort or a timeout that names no operation. Of these, 58 causes are included in Table~\ref{tab:crossbench}, excluding six root causes that affect no comparable execution and one target-dependent layout mismatch. On five benchmarks, 5,942 deviating comparable executions produce no runtime report in C or Rust. One cause can affect thousands of executions, as the slice of length \texttt{SIZE\_MAX} in the C2SaferRust \texttt{quotearg} accounts for 2,961 deviating runs, while reopening closed standard descriptors produces 195 deviating runs with no report.

Restricting the 103,400 comparable executions to fuzzing inputs leaves 96,491 executions across the five benchmarks. Comparing standard output and exit status identifies 17,095 deviations, while runtime detectors report on 12,104, of which 859 match C in standard output and exit status, so neither method identifies all executions the other does. Of the 72 reported causes introduced or absent from C, five are not detected by behavioral comparison on any of the evaluated comparable fuzzing inputs. They are two buffer overflows of C2SaferRust, one in \prog{pwd} and one in \prog{tail}, and one buffer overflow and two uninitialized memory accesses of PR2.

\begin{rqsummary}[Answer to RQ2.]
Despite their safety objectives, C2SaferRust and PR2 account for 19 of the 20 introduced memory safety and memory management defect causes. On the same four CoreUtils programs, a report of an introduced cause appears in 67.6\% of the comparable executions on fuzzing inputs of C2SaferRust and in 17.5\% of those of Claude Code. Runtime defect detection and behavioral comparison expose different defects, and neither alone identifies all affected executions.
\end{rqsummary}

\subsection{\textbf{RQ3.} Root Cause Analysis}
\label{sec:rq3}

\begin{figure}[t]
\centering
\includegraphics[width=\columnwidth]{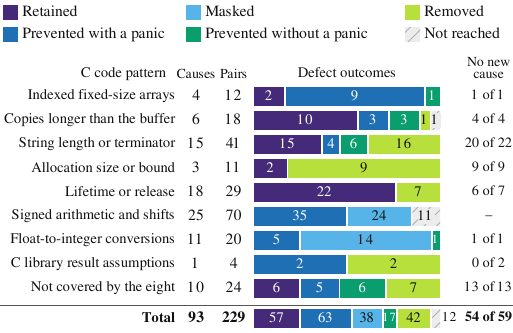}
\caption{Defect outcomes by C code pattern. Causes counts distinct C defect causes and Pairs counts their combinations with Rust implementations. Each bar gives outcome proportions within one pattern, and labels give pair counts. No new cause counts pairs removed or prevented without panic whose Rust implementations have no defect cause counted in RQ2.1.}
\label{fig:cpat}
\end{figure}

\para{RQ3.1 C code patterns behind the defects}
We identify 8 recurring C code patterns associated with 83 of the 93 C defect causes across the evaluated benchmarks. Figure~\ref{fig:cpat} gives each pattern with its causes and the outcome of every pair. The two arithmetic patterns, signed arithmetic and shifts, and floating-point-to-integer conversions, mostly result in prevention with a panic or masking. Only one of their 90 pairs is removed or prevented without a panic. For indexed fixed-size arrays, bounds checks prevent 9 of the 12 pairs with a panic. Memory accessed after its lifetime or never released is retained most, in 22 of 29 pairs, and 10 of these keep the raw pointer. Successful removal is associated with an incorrect allocation size or array bound, where an owned Rust value replaces the manual allocation, and with a C string operation that depends on a valid length or a terminator, where 22 pairs are removed or prevented without a panic and Rust sets the buffer when it is declared in 9 of them. Translations can also introduce defects in otherwise valid C operations, including borrowed pointer manipulation, buffer accesses, error handling and input parsing. RQ3.2 examines the translation decisions responsible.

\begin{table}[t]
\centering
\caption{Translation decisions behind behavioral deviations across the five benchmarks. Causes counts distinct deviation causes, Dev.\ runs the executions they explain, Disc.\ the causes classified as discrepancies, and Bench.\ the affected benchmarks. Each cause is assigned to one primary translation decision, and each execution is counted once.}
\label{tab:crossbench}
\footnotesize
\setlength{\tabcolsep}{3.2pt}
\begin{tabular}{@{}lrrrr@{}}
\toprule
Translation decision & Causes & Dev.\ runs & Disc. & Bench. \\
\midrule
Input interpretation & 102 & 9,839 & 0 & 2 \\
Data representation and interfaces & 10 & 4,078 & 2 & 4 \\
Error handling & 13 & 1,895 & 4 & 2 \\
Numeric semantics & 11 & 176 & 1 & 4 \\
Control flow and state & 10 & 125 & 0 & 3 \\
Ownership and resources & 5 & 676 & 1 & 2 \\
Memory access representation & 1 & 6 & 0 & 1 \\
Runtime and system interaction & 8 & 348 & 5 & 4 \\
\midrule
\textbf{Total} & \textbf{160} & \textbf{17,143} & \textbf{13} & \textbf{5} \\
\bottomrule
\end{tabular}
\end{table}

\para{RQ3.2 Translation decisions associated with the defects and the deviations}
Of 103,400 comparable executions, 17,241 differ from C in standard output or exit status. We exclude 98 deviations from classification due to a target-dependent layout mismatch: C2Rust declares \texttt{struct stat} as 128 bytes, while our x86-64 machine's C library uses 144 bytes. C2SaferRust inherits it. Table~\ref{tab:crossbenchbench} distributes the remaining 17,143 executions and 160 causes by benchmark, while Table~\ref{tab:crossbench} groups causes by translation decision.

Input interpretation accounts for the most causes and deviating executions, occurring in CoreUtils and TRACTOR. On TRACTOR, the replaced input readers accept different formats than the C library functions. Data representation and interfaces accounts for the second most deviating executions. This category and numeric semantics each occur across four benchmarks, while ownership and resources occurs in CoreUtils and PR2. Of the 58 CoreUtils causes, 26 occur only in automated translations, 30 only in uutils, and 2 in both. These comprise 52 semantic defects and 6 discrepancies, with 25 semantic defects among the 26 causes found only in automated translations. Of the 160 classified causes, 147 are semantic defects and 13 are discrepancies, including 5 of the 8 runtime and system interaction causes.

We assign each cause to one primary decision and each execution to one counted cause, grouping executions whose reports identify several faulty operations separately. Deviation causes explain differences in standard output and exit status, whereas introduced defect causes identify faulty Rust operations; they may overlap. Table~\ref{tab:decout} associates translation decisions with defect outcomes across the 229 pairs.

Five recurring translation decisions help explain the outcomes and defects identified in RQ1 and RQ2. First, the choice between raw pointers and bounds-checked accesses affects whether an invalid access is retained or stopped by a panic~\cite{cui2024unsafe,chen2026culpa}. In \prog{009\_\allowbreak{}stack\_\allowbreak{}buffer\_\allowbreak{}overflow}, C2Rust checks the array index and panics, while ACTOR Codex retains the memory error through a raw pointer. Second, replacing manual allocation and release with owned Rust values can remove lifetime defects and memory leaks~\cite{mccormack2024study}. In \prog{mutable-duplication-dag}, ACTOR Codex owns the graph nodes in a \texttt{Vec<Node>}, removing the use-after-free and memory leak retained by C2Rust. Third, rewriting a function without adapting its interface to surrounding C-style code can introduce defects. In the C2SaferRust translation of \prog{tail}, the allocation function returns a pointer to a local vector's buffer, which is released when the function returns but subsequently accessed by the caller. AddressSanitizer reports a use-after-free on 977 inputs. Chen et al.~\cite{chen2026c} report compilation errors from interface mismatches. Fourth, replacing return-value-based error handling with panicking operations can terminate executions in which C handles the error. This accounts for 22 defect causes involving failed standard output writes, seven introduced by automated translations and 15 absent from C in uutils. Fifth, wrapping and saturating arithmetic can mask a C defect without correcting the computation. In \prog{mutable-duplication-dag}, ACTOR Codex masks the integer overflow through \texttt{wrapping\_add}, but a subsequent bounds check panics on 49 of 53 inputs triggering C overflow.

\begin{table}[tbp]
\centering
\footnotesize
\caption{Behavioral deviation causes and executions by benchmark. Deviating executions counts the executions explained by the classified causes. Comparable executions counts all executions where C provides a reference. The classification excludes the target-dependent layout mismatch in CoreUtils.}
\label{tab:crossbenchbench}
\scriptsize
\setlength{\tabcolsep}{4pt}
\begin{tabular}{@{}lrrrrr@{}}
\toprule
 & Core. & TRACT. & CRUST & PR2 & RustMap \\
\midrule
Deviation causes & 58 & 91 & 4 & 4 & 3 \\
Deviating executions & 13,625 & 3,218 & 34 & 256 & 10 \\
Comparable executions & 53,317 & 46,015 & 551 & 3,428 & 89 \\
\bottomrule
\end{tabular}
\end{table}

\para{RQ3.3 C code patterns of the translations that remove or prevent the identified C defects}
The last column of Figure~\ref{fig:cpat} follows the 59 pairs whose C defect is removed or prevented without a panic. The 13 of them outside the eight patterns all come from uninitialized values. Of the 59 pairs, 54 lie in a Rust implementation with no introduced defect cause counted in RQ2.1, all of them in automated translations, and the one uutils pair lies in an implementation with a cause absent from C. Among the Rust implementations of C programs with counted defect causes, 36 remove or prevent every C cause without a panic, and 32 of them have no introduced defect cause counted in RQ2.1. However, 15 of these 32 still exhibit behavioral deviations through their input readers, while the other 17 match C on all evaluated comparable inputs. Removing or preventing every identified C defect therefore does not establish semantic preservation.

\begin{table}[t]
\centering
\scriptsize
\caption{Translation decisions associated with defect outcomes. Pairs gives the pairs with the outcome among the pairs with the decision. A pair may involve several translation decisions, so the denominators are not additive.}
\label{tab:decout}
\begin{tabular}{@{}llr@{}}
\toprule
Translation decision & Observed outcome & Pairs \\
\midrule
Retaining raw pointers & Retained & 34/47 \\
Bounds-aware indexing or copy & Prevented with a panic & 19/23 \\
Checked arithmetic & Prevented with a panic & 47/60 \\
Wrapping or saturating arithmetic & Masked & 33/52 \\
Explicit guard & Prevented without a panic & 9/17 \\
Ownership or allocation changes & Removed & 17/28 \\
Variable initialization & Removed or prevented without a panic & 21/23 \\
\bottomrule
\end{tabular}
\end{table}

\begin{rqsummary}[Answer to RQ3.]
Eight recurring C code patterns describe 83 of 93 counted C defect causes. Retaining raw pointers is associated with defect retention, while appropriate ownership and allocation changes can remove existing defects. Incorrect ownership conversions and interface mismatches introduce defects. Of 32 Rust implementations that remove or prevent every C cause and have no introduced defect cause counted in RQ2.1, 15 still exhibit behavioral deviations.
\end{rqsummary}

\section{Threats to Validity}
\label{sec:threats}

\para{External validity}
Of 64 programs, 58 have fewer than 3,000 LOC, six have 3,310 to 35,394, and 28 contain counted C defect causes. Findings may not generalize to larger projects. TRACTOR contributes 233 of 268 Rust implementations and may dominate aggregate findings, so we report per-benchmark results. Findings characterize published translations compiling and passing applicable existing tests, not all transpiler outputs or variability across repeated LLM-based translations. We assume translations follow their described methods.

\para{Internal validity}
Each campaign runs once, making results sensitive to random input generation. One campaign per C program and per Rust implementation gives Rust a larger combined budget. Runtime checks limit direct branch coverage comparisons. LLM-generated harnesses may affect execution despite validation against existing tests. One author classified defects and causes. We mitigate classification errors through re-execution and source inspection and retain mappings from every reported location to its cause for independent verification, but do not measure inter-researcher agreement.

\para{Construct validity}
Miri~\cite{jung2026miri} is not used, and enabled overflow checks and debug assertions affect outcomes. Assigning each cause the first class among reported locations and excluding six diagnostic types without memory accesses may limit cross-study comparisons. Code context covers each reported location's block and function, not call paths. The platform-dependent \texttt{struct stat} layout causes 98 deviating executions of two CoreUtils programs, retained as a finding but excluded from program logic comparisons. Matching standard output and exit status does not establish semantic equivalence, as RustMap's compressed files demonstrate. We assess source semantics through generated code and observed behavior, not transpilers' internal program comprehension capabilities.

\section{Related Work}
\label{sec:related}
We review prior work on how C-to-Rust translations are generated and evaluated, highlighting the limitations of existing approaches in assessing safety improvements and behavioral preservation.

\para{Empirical studies of translated code safety}

Wu et al.~\cite{wu2025security} and Chen et al.~\cite{chen2026c} study translations of Juliet programs with known vulnerabilities, with Chen et al.\ reporting retained bugs in 177 of 464 Rust programs and 77 introduced bugs. Li et al.~\cite{li2024translating} examine student translations, while Parrillo et al.~\cite{parrillo2026llm} evaluate LLM-generated cJSON translations using CVE-specific tests, fuzzing and Miri. Hassnain~\cite{hassnain2026retest} identifies 160 defects across translations from 11 systems through differential execution and source analysis. Tadesse et al.~\cite{tadesse2026code} assess seven CoreUtils translations used in our study. Pan et al.~\cite{pan2024lost} categorize LLM translation bugs, and Wu et al.~\cite{wu2025sok} assess translation security using an LLM. Our findings corroborate previously reported defect retention and behavioral masking. We further classify six defect outcomes across 229 pairs, investigate the underlying translation decisions, and combine behavioral comparison with runtime defect detection.

\para{Automated C-to-Rust translation}
C2Rust~\cite{c2rust} retains C structure and unsafe constructs~\cite{gao2026raw}. Program analysis approaches reduce unsafe code through lifetime analysis~\cite{emre2021translating}, reference conversion~\cite{zhang2023ownership,emre2023aliasing}, output parameter rewriting~\cite{hong2024don} and restricting supported C constructs~\cite{fromherz2026scylla}. LLM-based approaches employ slicing~\cite{nitin2025c2}, decision trees~\cite{gao2026raw}, compiler and test feedback~\cite{farrukh2026safetrans}, interface-based validation~\cite{zhou2026sactor}, segment-level feedback~\cite{shiraishi2026smartc2rust}, adversarial testing~\cite{li2025adversarial}, coding agents~\cite{11672907,shetty2024syzygy} and source mapping~\cite{cai2025rustmap}.

\para{Validating translated code}
Existing approaches employ differential fuzzing~\cite{eniser2024towards}, property-based testing~\cite{yang2025vert} and differential symbolic testing~\cite{bai2025rustassure}. Rust runtime checks may limit fuzzing exploration~\cite{zhuang2025don}. Our defect and deviation categories draw on previous taxonomies of Rust defects and translation errors~\cite{qin2024understanding,xu2021memory,pan2024lost}. We additionally examine deviations arising from language runtime differences, such as Rust reopening closed standard file descriptors before \texttt{main}.





\section{Conclusion}
\label{sec:conclusion}
We evaluated 268 Rust implementations of 64 C programs to investigate whether C-to-Rust translation improves safety while preserving defined program behavior. In only 59 of the 229 pairs of C defect causes and Rust implementations is the original C defect removed or prevented without a panic. C2SaferRust and PR2, despite their safety objectives, account for 19 of the 20 introduced memory safety and memory management defect causes. Our root cause analysis explains how incorrect ownership conversions, interface mismatches and other translation decisions contribute to these failures. Reducing unsafe constructs and passing existing tests do not establish safety or semantic correctness. Runtime defect detection and behavioral comparison should therefore be used together when evaluating C-to-Rust translations.

\bibliographystyle{IEEEtran}
\bibliography{ref}

\end{document}